\documentclass[aps,prd,onecolumn,nofootinbib,groupedaddress,superscriptaddress,10pt]{revtex4}  
\usepackage{graphicx}
\usepackage{epstopdf}
\usepackage{amsmath}
\usepackage{amsfonts}
\usepackage{amssymb}
\usepackage{appendix}
\usepackage{comment}
\usepackage{bbold}
\usepackage{color}
\usepackage{slashed}
\usepackage{subfigure}
\usepackage{setspace}
\usepackage{footnote}
\usepackage{multirow}
\usepackage{longtable}
\usepackage{braket}
\usepackage[letterpaper, portrait, top=0.75in, left=0.5in, right=0.4in, bottom=0.4in]{geometry}
\usepackage[colorlinks=true,allcolors=purple]{hyperref}
\usepackage[capitalize]{cleveref}

\newcommand{\beq}{\begin{equation}}
\newcommand{\eeq}{\end{equation}}

\usepackage{hyperref}
\definecolor{nicered}{rgb}{0.7,0.1,0.1}
\definecolor{nicegreen}{RGB}{53,170,102}
\definecolor{niceblue}{RGB}{57,94,221}
\definecolor{nicepurple}{RGB}{127, 38, 222}
\hypersetup{colorlinks,
			citecolor      = nicepurple, 
			linkcolor       = niceblue, 
			urlcolor        = nicegreen, 
			anchorcolor = niceblue}

\begin{document}

\singlespacing

\title{Long-Wavelength Oscillations in Muon-Neutrino Disappearance at DUNE}

\author{Olivia M. Bitter} 
\affiliation{Northwestern University, Department of Physics \& Astronomy, 2145 Sheridan Road, Evanston, IL 60208, USA}
\author{Andr\'{e} de Gouv\^{e}a} 
\affiliation{Northwestern University, Department of Physics \& Astronomy, 2145 Sheridan Road, Evanston, IL 60208, USA}
\author{Samuel Tello}
\affiliation{Carnegie Mellon University, Department of Physics, 5000 Forbes Avenue, Pittsburgh, PA 15213, USA}

\begin{abstract}

With the advent of the Jiangmen Underground Neutrino Observatory (JUNO) and  the upcoming Hyper-Kamiokande and the Deep Underground Neutrino Experiment (DUNE), neutrino oscillation physics is entering its precision era. In particular, we anticipate independent measurements of the parameters that define the different oscillation channels and allow mostly model-independent tests of the standard three-massive-active-neutrinos paradigm. The JUNO experiment, via precision measurements of $\bar{\nu}_{e}$ disappearance, can independently measure the two oscillation frequencies and row-$e$ of the leptonic mixing matrix. We investigate how well precision measurements of $\nu_{\mu}$ disappearance at DUNE translate into independent measurements of the two oscillation frequencies and row-$\mu$ of the leptonic mixing matrix. We find that, absent input from other experiments, DUNE is, practically, only sensitive to one oscillation frequency and one mixing parameter. Using information on the oscillation frequencies from reactor experiments, however, DUNE $\nu_{\mu}$ disappearance translates into a nontrivial measurement of $|U_{\mu2}|^2$ and allows for unique stress-tests of the standard paradigm. 


\end{abstract}

\maketitle

\section{Introduction}
\label{sec:Intro}
\setcounter{equation}{0}

Over the last thirty years, the status of neutrino oscillations evolved from hypothetical to discovered to established. With the advent of the ongoing Jiangmen Underground Neutrino Observatory (JUNO) \cite{JUNO:2015zny} and  the upcoming  Hyper-Kamiokande (HyperK) experiment \cite {Hyper-Kamiokande:2018ofw} and the Deep Underground Neutrino Experiment (DUNE) \cite{DUNE:2020ypp}, we are entering the precision era. Among the goals of this new generation of experiments is to stress-test the standard three-massive-active-neutrinos paradigm that successfully explains almost all neutrino oscillation data from a variety of sources -- the Sun, the atmosphere, nuclear reactors, accelerators -- using different detector technologies. 

The idea of a stress-test is to measure the oscillation frequencies and the amplitudes as independently as possible using different channels in a way that allows one to challenge the predictions of the standard paradigm without relying on specific new-physics hypotheses. So far, only a few of these have been carried out cleanly. An over-simplified example is as follows. At leading order, km-baseline reactor experiments~\cite{DayaBay:2007fgu,RENO:2012mkc,DoubleChooz:2006vya} measure the oscillation parameters $\Delta m^2_{31}$ and $|U_{e3}|^2$. Current long-baseline experiments~\cite{T2K:2023smv,NOvA:2025tmb} measure, via $\nu_{\mu}$ disappearance, $\Delta m^2_{31}$ and $|U_{\mu3}|^2$ and, via $\nu_{\mu}\to\nu_e$ appearance, $\Delta m^2_{31}$ and $|U_{\mu3}U_{e3}^*|$. Comparisons among these measurements allow one to learn if the different measurements of the oscillation frequency indeed agree and whether $(|U_{\mu3}U_{e3}^*|_{\nu_{\mu}\to\nu_e})^2=|U_{e3}|^2_{\bar{\nu}_e\to\bar{\nu}_e}\times |U_{\mu3}|^2_{\nu_{\mu}\to\nu_{\mu}}$. In this example, higher-order effects (and matter effects), of course, render the situation both more complicated and more interesting. Effects proportional to $\Delta m^2_{21}$ and the other elements of row-$e$ and row-$\mu$ of the mixing matrix impact the different observables differently and allow one to, assuming the standard paradigm, identify the neutrino-mass ordering and measure the $CP$-invariance-violating phase. 

The best-constrained elements of the neutrino mixing matrix are the ones in row-$e$ and column-3. The JUNO experiment, remarkably, is well on its way to measuring the two oscillation frequencies $\Delta m^2_{21}$ and $\Delta m^2_{31}$ (including, perhaps, its sign) and the magnitudes of all elements of row-$e$, $|U_{e1}|^2,|U_{e2}|^2,|U_{e3}|^2$, independent from input from any other experiment. Thanks to its long baseline, high statistics, and excellent energy resolution, JUNO is the only experiment to date capable of clearly observing both oscillation frequencies. 

Similar to JUNO's capability, precision measurements of $\nu_{\mu}$ disappearance allow, in principle, robust information on both oscillation frequencies and on  $|U_{\mu1}|^2,|U_{\mu2}|^2,|U_{\mu3}|^2$. The DUNE experiment, thanks to its long baseline, broad energy spectrum, and good energy resolution, is best positioned to provide information on row-$\mu$ of the mixing matrix that is at least partially independent from input from other experiments. 

We investigate DUNE's ability to measure sub-leading oscillation parameters via, exclusively, $\nu_{\mu}$ disappearance. We are especially interested in addressing two questions: (i) are the  $\nu_{\mu}$-disappearance data to be collected at DUNE sensitive to more than one oscillation frequency? and (ii) how well can the $\nu_{\mu}$-disappearance data to be collected at DUNE constrain $|U_{\mu1}|^2$ or $|U_{\mu2}|^2$? We address both questions under different hypotheses regarding what is known about other oscillation parameters. We will aim to be pedagogical and some of the results we discuss can be found elsewhere in the literature. There are other studies of sub-leading $\Delta m^2_{21}$-effects in next-generation long-baseline experiments, including \cite{Denton:2023zwa,Denton:2023qmd}; we comment on some of them in our concluding remarks. 

This manuscript is organized as follows. In Section~\ref{sec:pmumu}, we review the $\nu_{\mu}$ survival probability and introduce a parameterization that directly captures how it constrains the leptonic mixing matrix. In Section~\ref{sec:DUNE}, we briefly introduce the DUNE experiment and the details of our simulations. Our results are presented in Section~\ref{sec:results}, followed by concluding remarks in Section~\ref{sec:conclusions}.

\section{The Muon Neutrino Survival Probability}
\label{sec:pmumu}
\setcounter{equation}{0}

In a nutshell, DUNE measures the flux of $\nu_e$, $\nu_{\mu}$, and $\nu_{\tau}$\footnote{Unless otherwise noted, we refer to both neutrinos and antineutrinos using $\nu$.} at the far detector complex given a flux of different flavors at the source. Schematically, the $\nu_{\mu}$ flux in the far detector is given by $\Phi_{\mu}^{\rm far}=P_{\mu\mu}\Phi^{\rm near}_{\mu} + P_{e\mu}\Phi_{e}^{\rm near}$, where $P_{\alpha\beta}$, $\alpha,\beta=e,\mu,\tau$ are the $\nu_{\alpha\to\nu_{\beta}}$ oscillation probabilities, and we have neglected the $\nu_{\tau}$ content of the flux at the source. For the Long-Baseline Neutrino Facility (LBNF) beam, $\Phi_e^{\rm near}/\Phi_{\mu}^{\rm near}<0.01$ for neutrino energies up to several GeV~\cite{Marshall:2019vdy} and, for the energies of interest, $P_{\mu\mu}$ is significantly larger than  $P_{e\mu}$ away from the oscillation maximum. Given the detector's energy resolution and what we know about the neutrino oscillation parameters, it is safe to ignore the contribution from $\Phi_{e}^{\rm near}$ and assume that $\Phi_{\mu}^{\rm far}$ depends only on $P_{\mu\mu}$.\footnote{$\Phi_{\tau}^{\rm far}$ also contributes to the production of muons in the far detector if a $\tau$ is produced and decays into $\mu\nu_{\nu}\nu_{\tau}$. We also neglect this very tiny contribution.} We verified numerically this is indeed a good approximation. 

In vacuum, 
\begin{equation} 
P_{\mu\mu} = 1 - 4 \left( |U_{\mu1}|^2 |U_{\mu2}|^2 \sin^2\left( \frac{\Delta m^2_{21} L}{4 E} \right) + |U_{\mu1}|^2 |U_{\mu3}|^2 \sin^2\left( \frac{\Delta m^2_{31} L}{4 E} \right) + |U_{\mu2}|^2 |U_{\mu3}|^2 \sin^2\left( \frac{\Delta m^2_{32} L}{4 E} \right) \right),
\label{eq:Pmumu1} 
\end{equation}
where $E$ is the neutrino energy, $L$ is the baseline,  $U_{\alpha i}$, $\alpha=e,\mu,\tau$, $i=1,2,3$, are the elements of the leptonic mixing matrix, and $\Delta m^2_{ij}\equiv m_i^2-m_j^2$ are the neutrino mass-squared differences. $P_{\mu\mu}$ is only sensitive to $|U_{\mu1}|^2, |U_{\mu2}|,|U_{\mu3}|^2$ and we further assume $|U_{\mu1}|^2+|U_{\mu2}|+|U_{\mu3}|^2=1$ (one of the conditions associated to the unitarity of the mixing matrix) such that the different amplitudes associated to $P_{\mu\mu}$ depend only on two independent parameters. We define these to be $x,y\in[0,1]$:
\begin{eqnarray} 
x \equiv & |U_{\mu3}|^2, \label{eq:x} 
\\
y \equiv & \frac{|U_{\mu2}|^2}{1-|U_{\mu3}|^2}, \label{eq:y} 
\end{eqnarray}
or
\begin{equation}
|U_{\mu 1}|^2 \equiv (1-x)(1-y),~~|U_{\mu2}|^2 \equiv (1-x)y,~~|U_{\mu3}|^2 = x.
\end{equation}
This is strongly reminiscent of the standard parameterization for row-$e$ of the leptonic mixing matrix \cite{ParticleDataGroup:2026mpi}.\footnote{Explicitly, $\sin^2\theta_{13}\leftrightarrow x$ and $\sin^2\theta_{12}\leftrightarrow y$.}

For the DUNE baseline, $L=1300$~km and
\begin{equation}
\frac{\Delta m^2_{21}L}{4E}=0.13\left(\frac{\Delta m^2_{21}}{8\times 10^{-5}~\rm eV^2}\right)\left(\frac{\rm GeV}{E}\right).
\end{equation}
We are interested in $E\gtrsim 0.5$~GeV and hence the oscillation phase proportional to $\Delta m^2_{21}$ is always small. Under these circumstances, it is convenient to rewrite
\begin{equation} 
P_{\mu\mu} =1 - 4 \left[ (1 - x) x \sin^2\left(\frac{\Delta m^2_{\mu \mu}L}{4E}\right) + y(1-y) (1-x) \left( 1 -2x \sin^2\left(\frac{\Delta m^2_{\mu \mu}L}{4E}\right)\right)\left(\frac{\Delta m^2_{21}L}{4E}\right)^2\right] + \mathcal{O}\left(\frac{\Delta m^2_{21}L}{4E}\right)^3,      
\label{eq:Pmumu2} 
\end{equation}
where 
\begin{equation} 
\Delta m^2_{\mu\mu} \equiv \frac{|U_{\mu1}|^2}{1-|U_{\mu3}|^2} \Delta m^2_{31} + \frac{|U_{\mu2}|^2}{1-|U_{\mu3}|^2} \Delta m^2_{32}=\Delta m^2_{31}-y\Delta m^2_{21}.
\label{eq:Dmumu} 
\end{equation}
$\Delta m^2_{\mu\mu}$ was introduced in \cite{Nunokawa:2005nx,Minakata:2006gq}.\footnote{For a very recent discussion that includes matter effects, see \cite{Minakata:2026uuj}.}  It identifies the effective two-flavor mass-squared difference that defines the oscillation probability when effects proportional to $\Delta m^2_{21}$ are very small. For different oscillation channels (different values of $\alpha,\beta$ in $P_{\alpha\beta}$), the effective two-flavor mass-squared differences $\Delta m^2_{\alpha\beta}$ are different. This provides a very convenient way to compare different precision measurements of neutrino oscillation frequencies and allows one to codify, for example, how these provide information regarding the neutrino-mass ordering~\cite{Nunokawa:2005nx,Minakata:2006gq,Parke:2024xre}. (See also \cite{deGouvea:2005hk}. For a very recent discussion regarding current data, see \cite{Machado:2026shm}.) We will return to a related issue in Sec.~\ref{sec:results}.   

Finally, while matter effects at DUNE are significant for $P_{\mu e}$, they turn out to be very small for $P_{\mu\mu}$. This was noted in, for example, \cite{Minakata:2017ahk} and discussed in detail in \cite{Denton:2024thm}. We also verified it numerically for the energies and the baseline of interest. Hence, we will use the vacuum oscillation probabilities when analyzing and simulating DUNE $\nu_{\mu}$-disappearance data. 

In summary, $P_{\mu\mu}$ for the energies and baselines of interest is described very well by Eq.~(\ref{eq:Pmumu2}). It depends on four oscillation parameters: $x,y,\Delta m^2_{\mu\mu}$ (or $\Delta m^2_{31}$), and $\Delta m^2_{21}$. Deviations from an effective two-flavor approximation are of order $(\Delta m^2_{21}L/4E)^2$ and at most are of order several percent. The mixing parameter $x$ characterizes the amplitude of the dominant oscillation while $y$ defines the amplitude of the sub-leading effect.

\section{The DUNE Experiment}
\label{sec:DUNE}
\setcounter{equation}{0}


DUNE is a next-generation liquid-argon-time-projection-chamber (LArTPC) long-baseline experiment which will send neutrinos from Fermilab to Lead, South Dakota, 1300 km away \cite{DUNE:2020lwj}. 
DUNE Phase 1, which is planned to be operational in the early 2030s, is characterized by two 20~kton LArTPC modules at the far detector and a 1.2 MW neutrino beam. We assume that DUNE will collect data consistent with 1.1 × 10$^{21}$ protons on target per year \cite{DUNE:2020lwj} and we consider 10 years of data-taking in the so-called forward-horn-current mode, for a total of 240~kt$\cdot$MW$\cdot$years of data. 

Information regarding the neutrino scattering cross section was obtained from GLoBES \cite{Huber:2007em}, adjusting for $^{40}$Ar as the target in the DUNE far detectors, and we utilize publicly available beam-related flux files made available by the collaboration~\cite{FieldsDUNEFluxes}. Inspired by \cite{Kopp:2024lch,dunec}, we adopt a piecewise-constant reconstructed neutrino energy resolution: 20\% below 1~GeV, 10\% above 1~GeV. We also assume that backgrounds are negligible. 

\begin{figure}[htbp]
  \centering
  \includegraphics[width=0.45\textwidth]{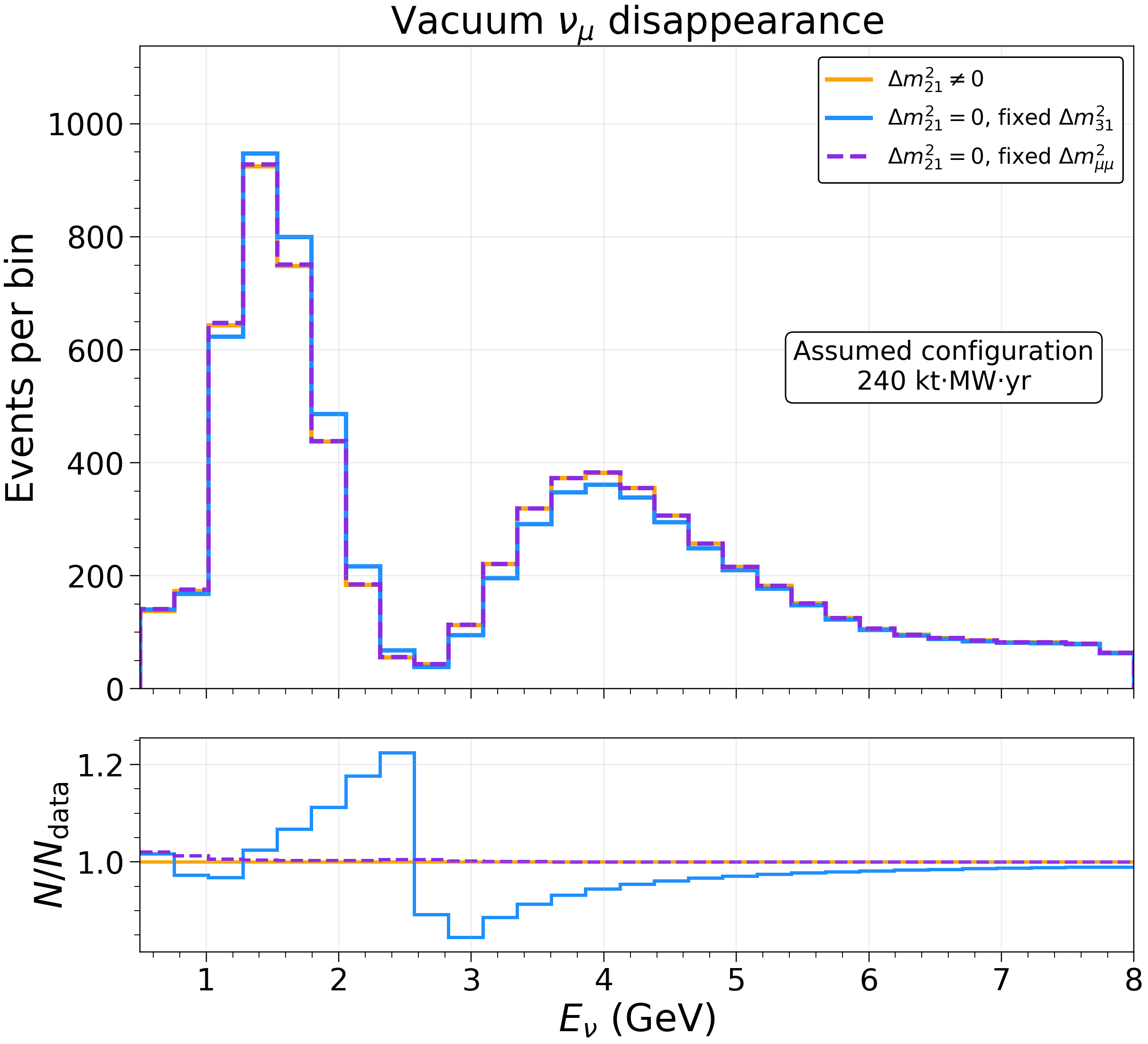}
  \caption{ $\nu_\mu$ events per reconstructed neutrino energy bin, assuming $\nu_{\mu}$ disappearance in vaccum. We assume the reconstructed energy resolution is  20\%  (10\%) for energies below (above) 1~GeV. The solid, orange line is consistent with the current best fit values of the oscillation parameters, except for $\delta_{\rm CP}$, fixed at zero, while the solid, blue and dashed, purple lines correspond to different $\Delta m^2_{21}=0$ limits, where all other parameters other than $\Delta m^2_{31}$ are kept fixed: The solid, blue line corresponds to $\Delta m^2_{31}$ fixed at its best fit value while the dashed, purple line corresponds to $\Delta m^2_{\mu \mu}$ fixed at its best fit value. The mass ordering is kept fixed and we assume it is known to be normal. See text for details. We assume 240~kt$\cdot$MW$\cdot$years of data.}
  \label{fig:hist}
\end{figure}
The expected number of events per reconstructed neutrino energy bin is depicted in Figure~\ref{fig:hist}, for different hypotheses concerning the neutrino oscillation parameters. Everywhere, we assume that the neutrino-mass ordering is normal ($\Delta m^2_{31}>0$) and assume it is known.  The solid, orange line corresponds to the best-fit values of all oscillation parameters according to the NuFit Collaboration~\cite{Esteban:2024eli},\footnote{NuFIT 6.1 (2025), see also \url{www.nu-fit.org}.} except for the $CP$-invariance-violating phase $\delta_{\rm CP}$, which we assume is zero. Explicitly, 
\begin{eqnarray}
& |U_{\mu1}|^2 = 0.24, ~~~|U_{\mu2}|^2 = 0.30~~~|U_{\mu3}|^3 = 0.46, \\
& \Delta m^2_{21} = 7.74 \times 10^{-5}~\rm{eV^2}, ~~~ \Delta m^2_{31} = 2.51 \times 10^{-3}~{\rm eV^2}, 
\end{eqnarray}
and hence 
\begin{equation}
 x= 0.46,~~~ y= 0.56,~~~\Delta m^2_{\mu\mu} = 2.47 \times 10^{-3}~\rm{eV^2}.
\end{equation}
Unless otherwise noted, the solid, orange line corresponds to our simulated data. The solid, blue line corresponds to the values of all oscillation parameters listed above except for $\Delta m^2_{21}$, set to zero. Instead, the dashed, purple line corresponds to the values of the all oscillation parameters list above except for $\Delta m^2_{21}$ and $\Delta m^2_{31}$. Here, $\Delta m^2_{21}$ is set to zero while $\Delta m^2_{31}$ is chosen such that $\Delta m^2_{\mu\mu}$ agrees with its best-fit value according to the NuFit Collaboration, i.e., $\Delta m^2_{31} = \Delta m^2_{\mu\mu}$. 

The bottom panel in Fig.~\ref{fig:hist} depicts ratios of the three curves. It indicates that, if $\Delta m^2_{31}$ is known, changes to $\Delta m^2_{21}$ visibly impact the DUNE $\nu_{\mu}$-disappearance data. However, the bulk of the dependency is encoded in $\Delta m^2_{\mu\mu}$; if the value of $\Delta m^2_{\mu\mu}$ is known but those of $\Delta m^2_{31}$ and $\Delta m^2_{21}$ are not, independent $\Delta m^2_{21}$-effects in the DUNE $\nu_{\mu}$-disappearance data are small. We quantify the situation in the next section.

\section{Results}
\label{sec:results}
\setcounter{equation}{0}

In this section, we analyze the simulated data, introduced in Sec.~\ref{sec:DUNE}, under different circumstances. We perform $\chi^2$ fits to the binned data and use 29 reconstructed neutrino energy bins of equal width, 0.25~GeV, from 0.5~GeV to 8~GeV, as in Fig.~\ref{fig:hist}.

\subsection{Muon-Neutrino Disappearance, Solo}

One of the strengths of the DUNE experiment is the access to a broad range of neutrino energies. In the case of $\nu_{\mu}$ disappearance, as illustrated in Fig.~\ref{fig:hist}, one can clearly see one minimum around 2.5~GeV and hints of a second minimum at lower energies. This is expected to translate into a precise measurement of the leading oscillation frequency  $\Delta m^2_{\mu\mu}$, and the amplitude of the leading oscillation, proportional to $x$ (see Eq.~\ref{eq:Pmumu2}). With this in mind, we first analyze the simulated data assuming that both $x$ and $\Delta m^2_{\mu\mu}$ are known with infinite precision. In this case, there remain only two free parameters: $\Delta m^2_{21}$ and $y$.

\begin{figure}[htbp]
  \centering
  \includegraphics[width=0.45\textwidth]{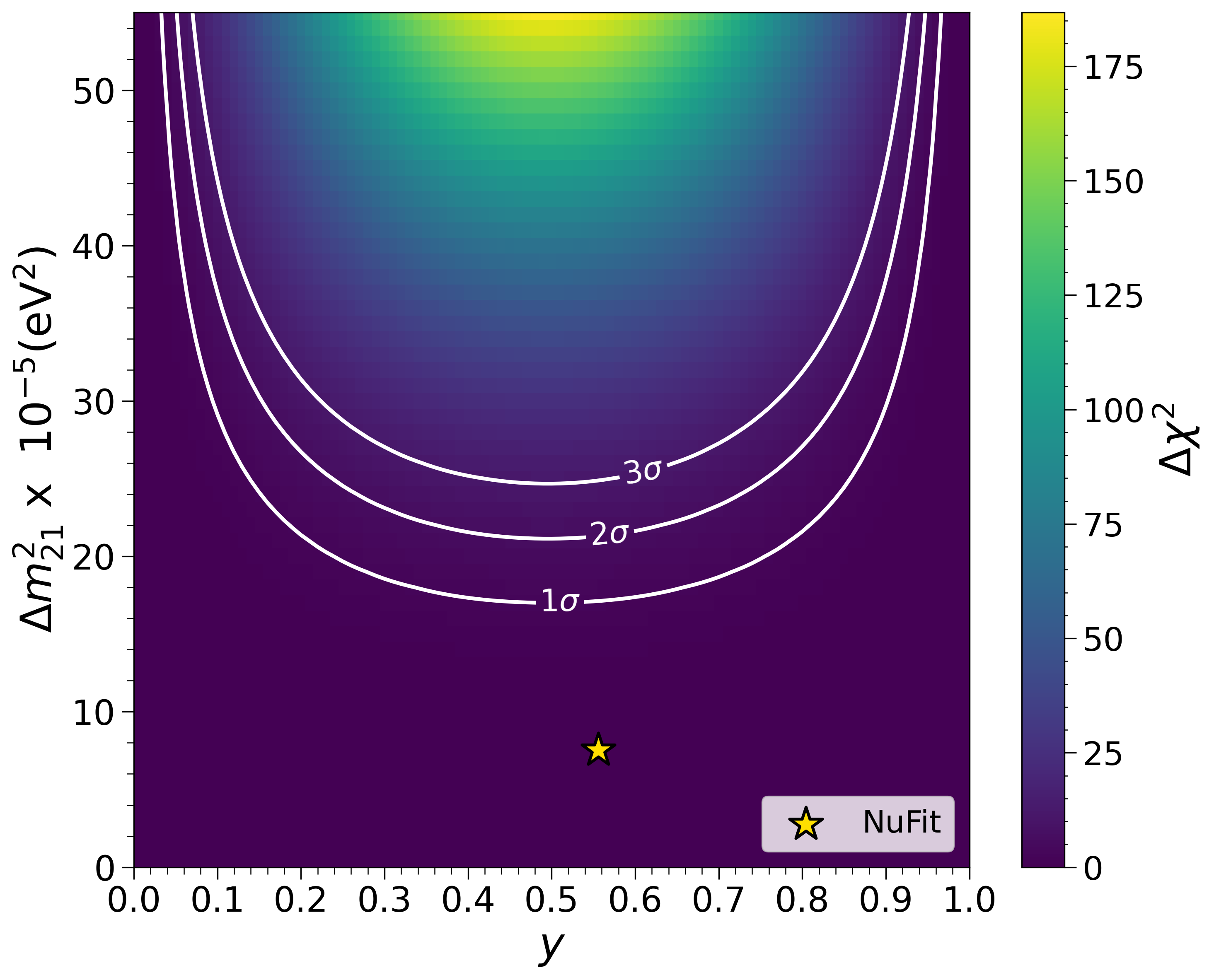}
  \caption{$\Delta \chi^2(y,\Delta m^2_{21})$ (defined to be $\chi^2(y,\Delta m^2_{21})$ minus the minimum value of $\chi^2(y,\Delta m^2_{21})$) in the $(y\times\Delta m^2_{21})$-plane. The input value of $(y,\Delta m^2_{21})$ is indicated with a star. $\Delta m^2_{\mu\mu}$ and $x$ are assumed to be known and equal to their best-fit values. We assume the mass ordering is known to be normal. The 1$\sigma$, 2$\sigma$, 3$\sigma$ curves correspond to $\Delta \chi^2$=2.30, 6.18, and 11.83, respectively. We assume 240~kt$\cdot$MW$\cdot$years of $\nu_{\mu}$-disappearance data.}
  \label{fig:2D_scan}
\end{figure}

Fig.~\ref{fig:2D_scan} depicts $\Delta \chi^2(y,\Delta m^2_{21})$ (defined to be $\chi^2(y,\Delta m^2_{21})$ minus the minimum value of $\chi^2(y,\Delta m^2_{21})$) in the $(y\times\Delta m^2_{21})$-plane. The input value of $(y,\Delta m^2_{21})$ is indicated with a star. The 1$\sigma$, 2$\sigma$, 3$\sigma$ curves correspond to $\Delta \chi^2$=2.30, 6.18, and 11.83, respectively. 

Fig.~\ref{fig:2D_scan} reveals that, even if $\Delta m^2_{\mu\mu}$ and $x$ are measured with infinite precision, the simulated $\nu_{\mu}$-disappearance data are marginally sensitive to $\Delta m^2_{21}$ and $y$. Indeed, $\Delta m^2_{21}=0$ is safely allowed at the one-sigma level. Similarly, all values of $y\in[0,1]$ are consistent with the simulated data. For this reason, there is also no robust upper bound on $\Delta m^2_{21}$; arbitrarily large values of $\Delta m^2_{21}$ are compensated by choosing $y$ values very close to zero or one. (For fixed $\Delta m^2_{\mu\mu}$, $P_{\mu\mu}$ is invariant under $y\leftrightarrow(1-y)$, as can be clearly seen in Fig.~\ref{fig:2D_scan}.)

\begin{figure}[htbp]
  \centering
  \includegraphics[width=.65\textwidth]{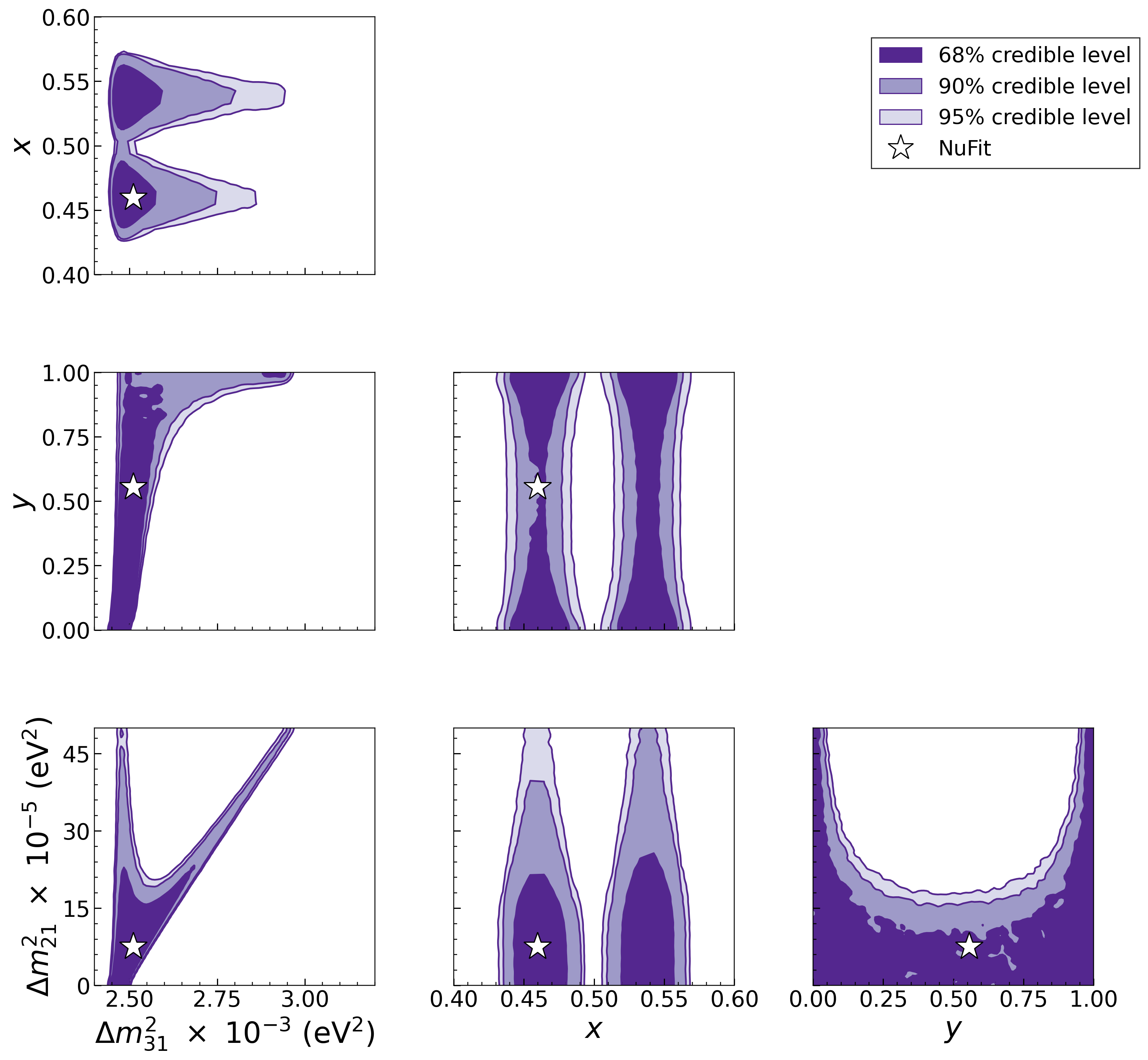}
  \caption{Correlated two-parameter posterior probabilities (for all subsets of $x,y,\Delta m^2_{31},\Delta m^2_{21}$) resulting from the analysis of simulated $\nu_{\mu}$-disappearance data. The two parameters not labelled are marginalized over.  The input values of $x,y,\Delta m^2_{31},\Delta m^2_{21}$ are indicated with a star.  The different contours correspond to 68\%, 90\%, and 95\% C.L. We assume 240~kt$\cdot$MW$\cdot$years of $\nu_{\mu}$-disappearance data. }
  \label{fig:4D_scan}
\end{figure}

Next, we perform a four-parameter fit to the simulated $\nu_{\mu}$-disappearance data. Our results are depicted in Figure~\ref{fig:4D_scan}. We use PyMultiNest with 100,000 live points to scan and marginalize over the four-dimensional parameter space \cite{Buchner2014}. We assume flat priors on $\Delta m^2_{21},\Delta m^2_{31}, x, y$ inside
\begin{eqnarray}
& \Delta m^2_{21} \in [0,50] \times 10^{-5}~\rm{eV^2}, ~~~\Delta m^2_{31} \in [2.4,3.2]\times 10^{-3}~{\rm eV^2}, \\
& x \in [0,1], ~~~ y\in [0,1].
\end{eqnarray}
The different contours correspond to 68\%, 90\%, and 95\% Bayesian Credible Level (C.L.).

 The bottom-right pane of Fig.~\ref{fig:4D_scan} is strongly reminiscent of Fig.~\ref{fig:2D_scan}, indicating that assuming $\Delta m^2_{\mu\mu}$ and $x$ to be well constrained by the same $\nu_{\mu}$-disappearance data  is a very good approximation. It also reveals, indirectly, that, absent any input other that the $\nu_{\mu}$-disappearance data, one is able to measure, with very good precision $\Delta m^2_{\mu\mu}$ and $x$. Furthermore, measurements of $x$ are not strongly correlated with those of the other three oscillation parameters.  On the other hand, if no external input on $\Delta m^2_{21}$ or $y$ is included, the simulated $\nu_{\mu}$-disappearance data cannot measure $\Delta m^2_{31}$ especially precisely. This is easy to understand: Larger values of $\Delta m^2_{31}$ lead to the same value of $\Delta m^2_{\mu\mu}$ if one allows for  larger values of $\Delta m^2_{21}$. This works best when $y$ approaches one, as can be seen in the middle-left panel of Fig.~\ref{fig:4D_scan}. As $y$ approaches zero, $\Delta m^2_{31}$ is much better constrained since, in this limit, $\Delta m^2_{\mu\mu}=\Delta m^2_{31}$. This explains the two-prong shape of the bottom-left panel of Fig.~\ref{fig:4D_scan}. Finally, one cannot extract any meaningful constraint on $y$.
  
\subsection{Muon-Neutrino Disappearance, in Tandem}
\label{sec:DUNEplus}

Results from other oscillation experiments can help improve the sensitivity of the simulated $\nu_{\mu}$-disappearance data to  the oscillation parameters of interest. The price of including external input in the analyses is the reduced model-independency of the results, as we discuss more carefully when appropriate. In this subsection, we concentrate on the impact of including information on $\bar{\nu}_e$ disappearance from reactor data, for a couple of  reasons. First, combined with the simulated $\nu_{\mu}$-disappearance data, we are performing a ``disappearance-only'' analysis. This can be compared, for example, with an ``appearance-only analysis'' that could include, for example, $\nu_{\mu}\to\nu_e$ oscillation data from HyperK and DUNE and $\nu_{\mu}\to\nu_{\tau}$ oscillation data from DUNE. Second, while $\nu_{\mu}$ disappearance and $\bar{\nu}_{e}$ disappearance share, in the standard paradigm, the same oscillation frequencies, they constrain independent entries of the leptonic mixing matrix: $\nu_{\mu}$ disappearance depends on row-$\mu$, $|U_{\mu1}|^2$, $|U_{\mu2}|^2$, and $|U_{\mu3}|^2$,  while  $\bar{\nu}_{e}$ disappearance depends on row-$e$, $|U_{e1}|^2$, $|U_{e2}|^2$, and $|U_{e3}|^2$. This allows us to concentrate on information that is virtually unique to the $\nu_{\mu}$-disappearance data, in this case the parameter $y$ (or $|U_{\mu 2}|^2$). 

We start by combining the simulated $\nu_{\mu}$-disappearance data with, mostly,  those from the km-baseline reactor experiments Daya Bay \cite{DayaBay:2007fgu}, RENO \cite{RENO:2012mkc}, and Double Chooz \cite{DoubleChooz:2006vya}. The reason for this is that, like the simulated $\nu_\mu$ disappearance data, the data from km-baseline reactor experiments is dominated by a single oscillation frequency. In the case of $\bar{\nu}_e$ disappearance, the effective two-flavor oscillation frequency is proportional to $\Delta m^2_{ee}$ \cite{Nunokawa:2005nx,Minakata:2006gq,Parke:2016joa}, defined as
\begin{equation} 
\Delta m^2_{ee} = \cos^2\theta_{12} \Delta m^2_{31} + \sin^2\theta_{12} \Delta m^2_{32} = \Delta m^2_{31}-\sin^2\theta_{12}\Delta m^2_{21}. \label{eq:DMee} 
\end{equation}
Here we are using the standard parameterization of the leptonic mixing matrix \cite{ParticleDataGroup:2026mpi}. We will consider that the data from the km-baseline reactor experiments can be captured by a Gaussian prior on the value of $\Delta m^2_{ee}$. In our analysis, we use the result presented in \cite{Esteban:2024eli},
\begin{equation}
\Delta m^2_{ee} = (2.54 \pm 0.05) \times 10^{-3} ~\rm eV^2.
\end{equation} 
This is similar to the last results published by Daya Bay, $\Delta m^2_{ee}=(2.52\pm 0.06) \times 10^{-3} ~\rm eV^2$ \cite{dayabayc}.  We also need external input on the value of $\sin^2\theta_{12}$ (or $|U_{e2}|^2$). That is provided by solar neutrino data and reactor experiments with very long baselines (KamLAND \cite{KamLAND:2008dgz}  and JUNO \cite{JUNO:2015zny}). We choose the best-fit value according to NuFit, $\sin^2\theta_{12}=0.308$ and, in our analysis, assume it is known with infinite precision. 

Measurements of both $\Delta m^2_{ee}$ and $\Delta m^2_{\mu\mu}$ do not allow one to determine both $\Delta m^2_{21}$ and $y$ independent from $\Delta m^2_{31}$. Instead, they impose a constraint:
\begin{equation}
(y-\sin^2\theta_{12})\Delta m^2_{21} = \Delta m^2_{ee}-\Delta m^2_{\mu\mu}.
\label{eq:constraint}
\end{equation}
There are some robust consequences of this relation. For example, keeping in mind that $\Delta m^2_{21}$ is, in the standard parameterization, defined to be positive, this relation would translate into $y>\sin^2\theta_{12}$ if, experimetally, $\Delta m^2_{ee}>\Delta m^2_{\mu\mu}$. Roughly speaking, we expect constraints on $\Delta m^2_{21}$ and $y$ to resemble a convolution of Eq.~(\ref{eq:constraint}) and the curves that shape Fig.~\ref{fig:2D_scan}.
 
\begin{figure}[htbp]
  \centering
  \includegraphics[width=.65\textwidth]{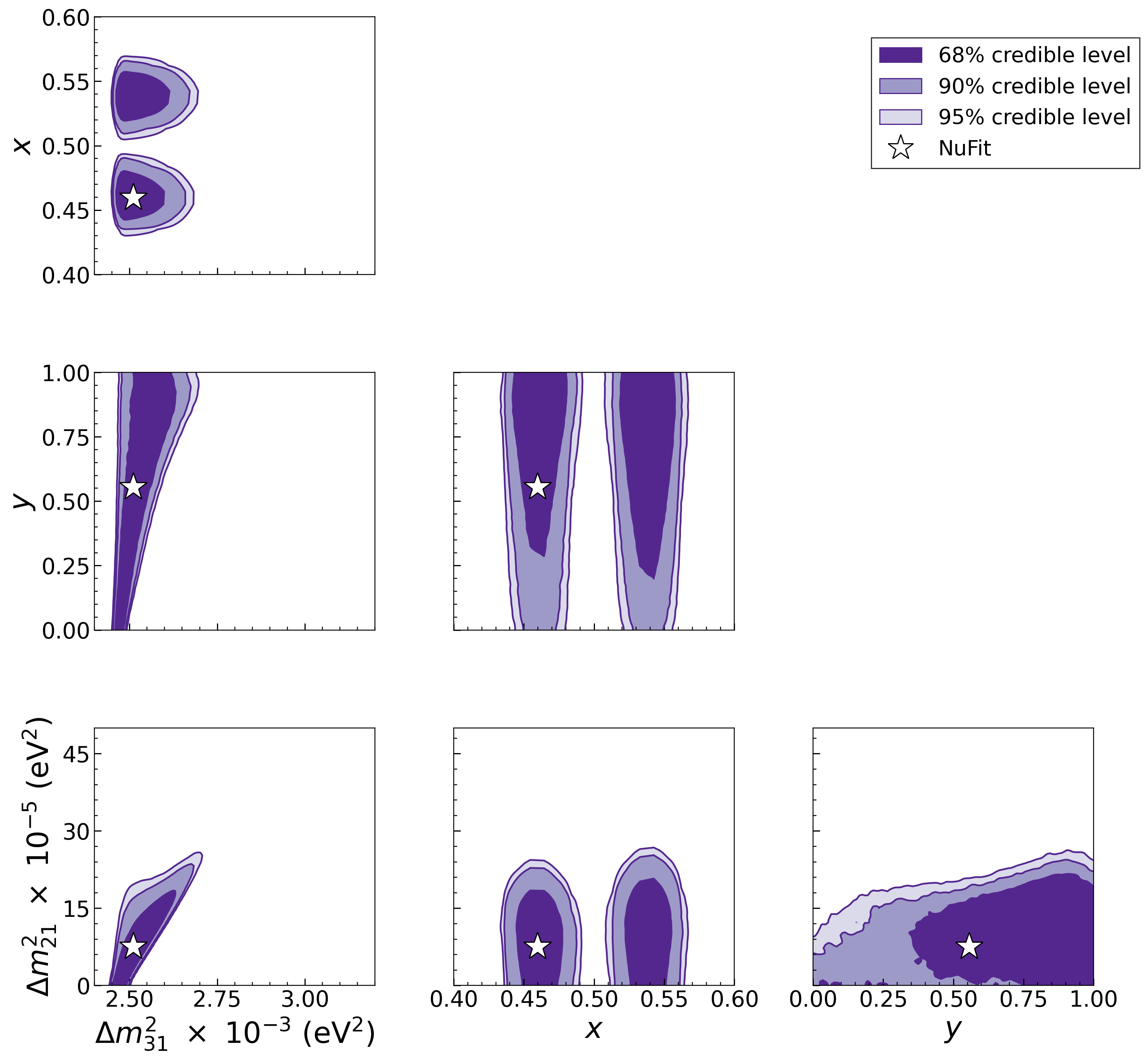}
  \caption{Correlated two-parameter posterior probabilities (for all subsets of $x,y,\Delta m^2_{31},\Delta m^2_{21}$) resulting from the analysis of simulated $\nu_{\mu}$-disappearance data, including a prior on $\Delta m^2_{ee}$ from km-baseline reactor experiments. The two parameters not labelled are marginalized over.  The input values of $x,y,\Delta m^2_{31},\Delta m^2_{21}$ are indicated with a star.  The different contours correspond to 68\%, 90\%, and 95\% C.L. We assume 240~kt$\cdot$MW$\cdot$years of $\nu_{\mu}$-disappearance data. }
  \label{fig:4D_scan_prior}
\end{figure}

Figure~\ref{fig:4D_scan_prior} depicts the results of our four-parameter fit including the $\Delta m^2_{ee}$ prior. Our analysis procedure parallels the one spelled out in the previous subsection. Here, arbitrarily large values of $\Delta m^2_{31}$ and $\Delta m^2_{21}$ are no longer allowed, and $\Delta m^2_{21}$ is constrained to be safely much smaller than $\Delta m^2_{31}$. Quantatively, we find $\Delta m^2_{21} < 1.93\times 10^{-4}$~eV$^2$ at 90\% C.L.. On the other hand, $\Delta m^2_{21}=0$ is still allowed. All values of $y\in[0,1]$ are allowed, but there is a preference for values of $y$ larger than 0.5 (quantitatively, $y > 0.5$ at 69\% C.L.). Our result indicates that the combination of $\Delta m^2_{\mu\mu}$ and $\Delta m^2_{ee}$, both effective two-flavor frequencies, can be used not only to determine the neutrino-mass ordering but also to disentangle the two independent mass-squared differences. 

\begin{figure}[htbp]
  \centering
  \includegraphics[width=.45\textwidth]{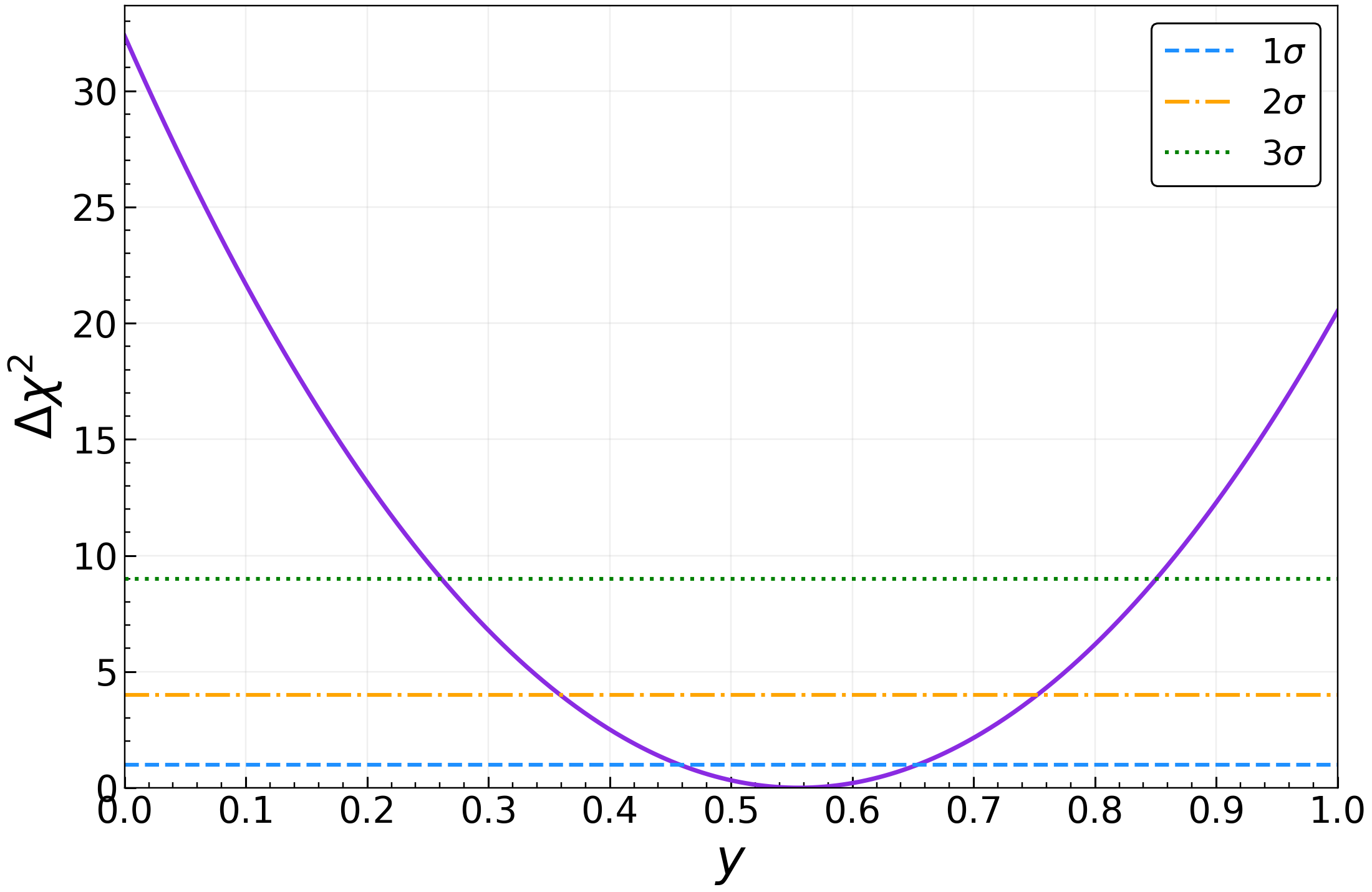}
  \caption{$\Delta \chi^2$ as a function of $y$, assuming both mass-squared differences (including the mass ordering, assumed to be normal) and $x$ are known with infinite precision and are kept fixed at their current best-fit values. We assume 240~kt$\cdot$MW$\cdot$years of $\nu_{\mu}$-disappearance data.}
  \label{fig:1D_scan_prior}
\end{figure}

Finally, we choose to combine the simulated $\nu_{\mu}$-disappearance data with data from both km-baseline reactor experiments and JUNO. JUNO measures $\Delta m^2_{31}$ and $\Delta m^2_{21}$, mostly independently, and with exquisite precision. If both mass-squared differences were known exactly, along with $x$, the simulated $\nu_{\mu}$-disappearance data would be a function of only $y$. Figure~\ref{fig:1D_scan_prior} depicts $\Delta \chi^2$ as a function of $y$, assuming both mass-squared differences and $x$ are know with infinite precision and are kept fixed at their current best-fit points. In this case, the simulated $\nu_{\mu}$-disappearance data translate into a non-trivial measurement of $y=0.56 \pm 0.10$. 

In order to gauge the impact of future long-baseline reactor data more quantitatively, we assume that those translate into priors on both $\Delta m^2_{21}$ and $\Delta m^2_{31}$. We assume the future best-fit values to agree with the current NuFit results and the uncertainties to agree with the projected 6-year uncertainties reported by JUNO \cite{JUNO:2022mxj}: 0.2\% for $\Delta m^2_{31}$ and 0.3\% for $\Delta m^2_{21}$. Explicitly,
\begin{equation}
\Delta m^2_{31} = (2.511 \pm 0.005)\times 10^{-3}~\rm eV^2~~~~\Delta m^2_{21} = (7.537 \pm 0.023)\times 10^{-5}~\rm eV^2.
\label{eq:JUNOfuture}
\end{equation}

\begin{figure}[htbp]
  \centering
  \includegraphics[width=.45\textwidth]{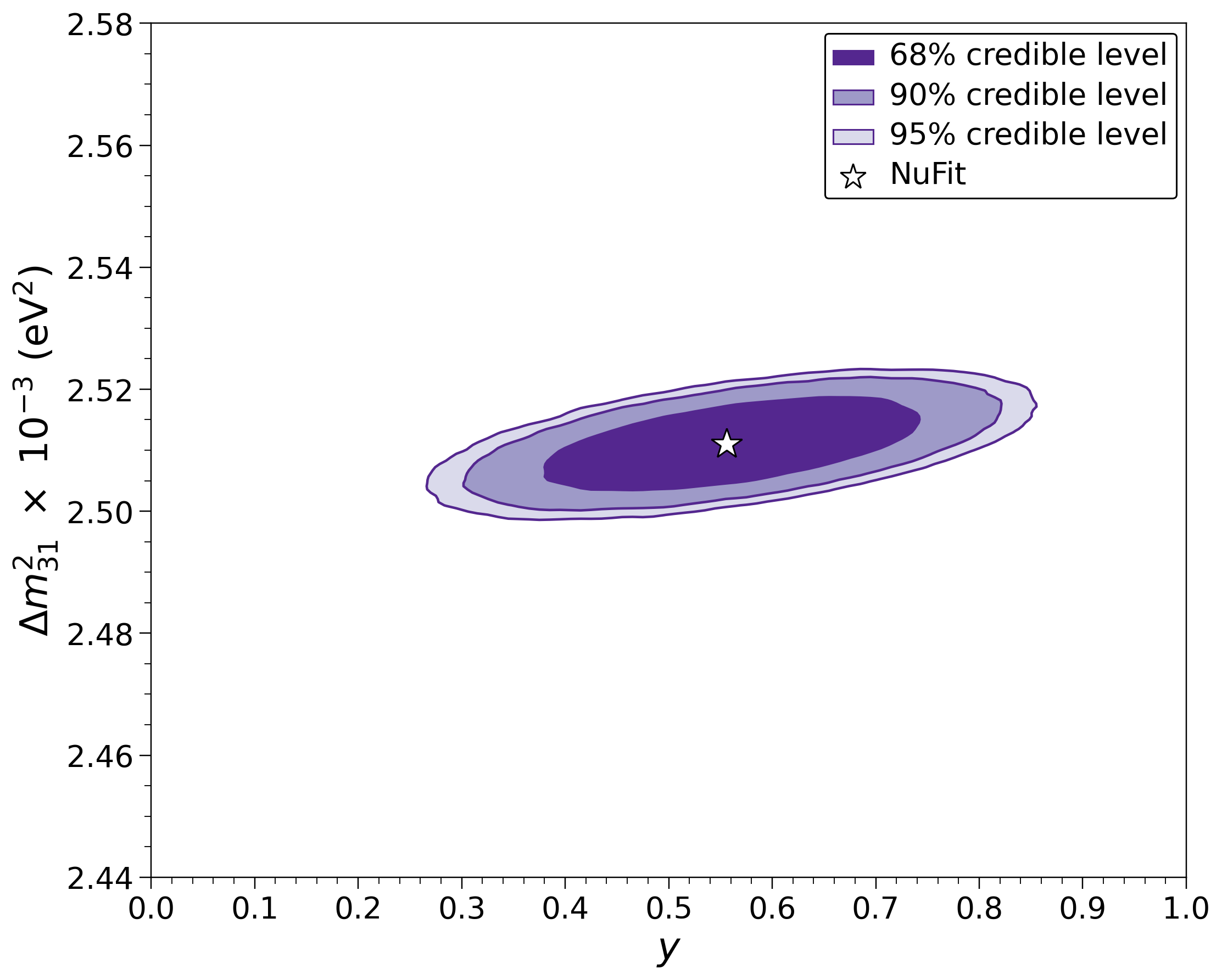}
  \caption{Correlated two-parameter posterior probabilities for  $y$ and $\Delta m^2_{31}$ resulting from the analysis of simulated  $\nu_{\mu}$-disappearance data, including a prior on  $\Delta m^2_{21}$ and $\Delta m^2_{31}$. See text for details. $\Delta m^2_{21}$ and $x$ are marginalized over.  The input value of $(y,\Delta m^2_{31})$ is indicated with a star.  The different contours correspond to 68\%, 90\%, and 95\% C.L. We assume 240~kt$\cdot$MW$\cdot$years of $\nu_{\mu}$-disappearance data.}
  \label{fig:4D_scan_all_priors}
\end{figure}

Figure~\ref{fig:4D_scan_all_priors} depicts the results of our four-parameter fit including the $\Delta m^2_{21}$ and $\Delta m^2_{31}$  priors. Our analysis procedure parallels the one spelled out in the previous subsection. Here, we only depict the allowed region in the $(y\times \Delta m^2_{31})$-plane, where $\Delta m^2_{21}$ and $x$ are marginalized over. The results on the other subspaces are virtually uncorrelated and in the case of the mass-squared differences, dominated by the priors. As discussed earlier, the simulated $\nu_{\mu}$-disappearance data is mostly sensitive to $\Delta m^2_{\mu\mu}$, as reflected in the positive correlation between $\Delta m^2_{31}$ and $y$. At 68\% C.L., we constrain $y\in[0.44, 0.68]$.

\section{Concluding Remarks}
\label{sec:conclusions}
\setcounter{equation}{0}
\setcounter{footnote}{0}

Neutrino oscillation physics is entering its precision era. The JUNO experiment, via precision measurements of $\bar{\nu}_{e}$ disappearance, will, very soon, measure the two oscillation frequencies and row-$e$ of the leptonic mixing matrix, $|U_{e1}|^2, |U_{e2}|^2, |U_{e3}|^2$, independent from input from any other experiment. Given its long baseline, broad energy spectrum, and good energy resolution, we investigate whether the DUNE experiment can, via precision measurements of $\nu_{\mu}$ disappearance, provide information on the oscillation frequencies and row-$\mu$ of the mixing matrix, $|U_{\mu1}|^2, |U_{\mu2}|^2, |U_{\mu3}|^2$,  that is at least partially independent from input from other experiments. In particular,  The next-generation long-baseline experiments provide the first opportunity to measure $|U_{\mu2}|^2$ (or $|U_{\mu1}|^2$) independent from other elements of the mixing matrix. 

We assume the neutrino-mass ordering is normal and known; we expect very similar results if one assumes the mass ordering is known to be inverted.  This is a reasonable assumption: By the time DUNE has collected a large $\nu_{\mu}$-disappearance sample, it is widely anticipated that DUNE ($\nu_{\mu}\to\nu_e$)-appearance data will have robustly determined the mass ordering. We also assume unitarity of row-$\mu$ of the mixing matrix and parameterize $|U_{\mu1}|^2, |U_{\mu2}|^2, |U_{\mu3}|^2$ using two independent, uncorrelated parameters, $x$, and $y$, defined in Eqs.~(\ref{eq:x}) and (\ref{eq:y}), respectively. We simulate and analyze 240~kt$\cdot$MW$\cdot$years of neutrino (forward-horn-curent) data. Our simulations reveal that, for the conditions expected of the DUNE experiment, $\nu_{\mu}$ disappearance is, practically, sensitive to $x$ (or $|U_{\mu3}|^2$) and one mass-squared difference: $\Delta m^2_{\mu\mu}$. Hence an effective two-flavor approximation works well for $\nu_{\mu}$ disappearance at DUNE. 

The situation improved significantly if the simulated $\nu_{\mu}$-disappearance data is combined with other high-precision measurements of oscillation parameters. We first evaluated the impact of including a prior on $\Delta m^2_{ee}$ on our analysis of simulated $\nu_{\mu}$-disappearance data. Here, in a nutshell, we investigated whether different measurements that are well-approximated by a two-flavor system can be combined into a measurement of the two independent oscillation frequencies. We find that while the simulated data are unable to exclude $\Delta m^2_{21}=0$, they do point to a clear upper bound to  $\Delta m^2_{21}$ and a slightly preferred range for $y$. We ultimately extracted a relevant measurement of $y$ (proportional to $|U_{\mu2}|^2$) taking into account very precise future measurements of both $\Delta m^2_{21}$ and $\Delta m^2_{31}$, as is expected from several years of JUNO data. In particular, we find that, with input from future JUNO data, the simulated $\nu_{\mu}$-disappearance data should be able to measure $y$ with approximately 20\% precision.

We investigated whether more statistics or better energy resolution would translate into a qualitatively different picture and found the answer to be no. More quantitatively, when combining ten times more (2400~kt$\cdot$MW$\cdot$years) simulated $\nu_{\mu}$-disappearance data with a prior on $\Delta m^2_{ee}$, we found $\Delta m^2_{21} <1.57 \times10^{-4}$~eV$^2$ at 90\% C.L., only a modest improvement on the result we reported in Sec.~\ref{sec:DUNEplus}. Similarly, when we improved the energy resolution by a factor of two, we found only a marginal improvement over the bound presented in Sec.~\ref{sec:DUNEplus}. We expect that qualitatively different results requires a longer baseline, keeping in mind that sub-leading effects grow with $L^2$ for fixed $E$.\footnote{The other option is to consider lower-energy neutrinos. In the case of $\nu_{\mu}$ disappearance, there is a low-energy threshold associated to the muon mass. For quasi-elastic scattering neutrino--nucleon scattering, this corresponds to $E\gtrsim m_{\mu}$, the muon mass.} 

While we concentrated on the DUNE baseline and energy spectrum, we could also have examined $\nu_{\mu}$ disappearance for the HyperK baseline and energy spectrum. Our choice was driven by the  interest in understanding the impact of DUNE's broad-band beam. Furthermore, at HyperK, the effective two-flavor approximation is expected to work much better than it does at DUNE, thanks to HyperK's shorter baseline, $L=295$~km. This translates into 
\begin{equation}
\left(\frac{\Delta m^2_{21}L}{4E}\right)_{\rm HyperK}=0.03\left(\frac{\Delta m^2_{21}}{8\times 10^{-5}~\rm eV^2}\right)\left(\frac{\rm GeV}{E}\right),
\end{equation}
such that corrections to the two-flavor approximation (see Eq.~(\ref{eq:Pmumu2})) are tiny. However, HyperK can measure $\Delta m^2_{\mu\mu}$ and $x$ (or $|U_{\mu3}|^2$) approximately as precisely as DUNE so many of the results we discuss here would be qualitatively similar for simulated HyperK data. One can also imagine, assuming they are consistent, combining the two data sets. This would lead to quantitatively better results for the analyses we reported in Sec.~\ref{sec:DUNEplus}.

There are other studies associated to long-baseline experiments and effects related to $\Delta m^2_{21}$. Ref.~\cite{Denton:2023zwa} discusses the sensitivity of DUNE $\nu_{\mu}$ disappearance and ($\nu_{\mu}\to\nu_e$)-appearance to, among others, the oscillation parameters $\Delta m^2_{21}$ and $\sin^2\theta_{12}$; they also consider different priors on oscillation parameters from other experiments. They find that DUNE data can rule out $\Delta m^2_{21}=0$. This highlights the impact of the ($\nu_{\mu}\to\nu_e$)-appearance channel when it comes to sub-leading oscillations. This is not surprising. One of major goals of the DUNE collaboration (and the HyperK collaboration) is to constrain the $CP$-odd phase $\delta_{\rm CP}$ \cite{ParticleDataGroup:2026mpi} and potentially observe $CP$-invariance violation. This is only possible if one is sensitive to $\Delta m^2_{21}$ effects (i.e., $CP$-invariance-violating effects vanish when $\Delta m^2_{21}\to 0$).

Ref.~\cite{Denton:2023qmd}, instead, concentrates on $\nu_{\mu}$ disappearance and its sensitivity to the $CP$-odd phase $\delta_{\rm CP}$. Different inputs from different experiments are included and play an important role. A very quick summary is that, in the standard parameterization \cite{ParticleDataGroup:2026mpi}, $|U_{\mu2}|^2 \sim\cos^2\theta_{12}\cos^2\theta_{23}-\sin2\theta_{12}\sin2\theta_{23}\sin\theta_{13}\cos\delta_{\rm CP}/2$. Hence, if all mixing angles are known,  a measurement of $|U_{\mu2}|^2$ translates into a measurement of $\delta_{\rm CP}$. We refer to \cite{Denton:2023qmd} for a much more thorough discussion, more details, and the results. 

All results we presented so far correspond to the input value $\delta_{\rm CP}=0$. This corresponds to, if all other mixing parameters are held fixed, the smallest value of $y$ (or $|U_{\mu2}|^2$). The largest value of $y$ corresponds to the ``other'' $CP$-invariance conserving possibility, $\delta_{\rm CP}=\pi$. Our results do not depend strongly on the true value of $\delta_{\rm CP}$. We repeated our analyses for $\delta_{\rm CP} = - \frac{\pi}{2}$, favored by the current long-baseline oscillation data~\cite{T2K:2025wet}.  Repeating the analysis performed in Sec.~\ref{sec:DUNEplus} assuming future JUNO-related priors on $\Delta m^2_{21}$ and $\Delta m^2_{31}$  (Eq~(\ref{eq:JUNOfuture})), we find $y\in[0.57, 0.81]$ at 68\% C.L.. Similarly, if we assume all parameters except $y$ are known with exquisite precision, the $\nu_{\mu}$-disappearance data translates into $y = 0.68 \pm 0.10$ for true $\delta_{\rm CP} = - \frac{\pi}{2}$(compared to $y=0.56 \pm 0.10$ for true $\delta_{\rm CP}=0$).

There is, in principle, another way to access $|U_{\mu2}|^2$, using solar data. For the most part, high-energy (above a few MeV) solar neutrino data measure $|U_{e2}|^2$ and $|U_{\mu2}|^2+|U_{\tau 2}|^2$. The reason is that, at leading order, one cannot distinguish neutral-current $\nu_{\mu}$ and $\nu_{\tau}$ scattering. At next-to-leading order, however, the fact that the muon and tau have different masses leads to different cross sections and hence the possibility of distinguishing the $\nu_{\mu}$ and $\nu_{\tau}$ components of the solar neutrino flux. This possibility was explored in  \cite{Mishra:2023jlq,Brdar:2023ttb,Kelly:2024tvh}.

We conclude with a naive application associated to directly measuring $|U_{\mu 2}|^2$. The measurements of the magnitudes of the elements of row-$\mu$ discussed here are, once the oscillation frequencies are known, independent from other measurements of the elements of the mixing matrix. The same goes for JUNO and the measurements of row-$e$. With these, we can calculate $|U_{\mu 1}U_{e1}^*|$, $|U_{\mu 2}U_{e2}^*|$, and $|U_{\mu 3}U_{e3}^*|$. Measurements of $\nu_{\mu}\to\nu_e$ appearance in HyperK and DUNE, in turn, measure, assuming unitarity and that the oscillation frequencies are known, $|U_{\mu 2}U_{e2}^*|$, $|U_{\mu 3}U_{e3}^*|$, and the angle that $U_{\mu 2}U_{e2}^*$ and $U_{\mu 3}U_{e3}^*$ define in the complex plane (this is the phase that directly characterizes $CP$-invariance violation in this channel). This type of comparison between disappearance- and appearance-extracted parameters serves as non-trivial stress-test of the standard paradigm and requires input that can only be provided by $\nu_{\mu}$ disappearance.



\section*{Acknowledgements}
AdG thanks Orlando Peres for comments on an advanced draft of this manuscript and the Instituto de F\'{\i}sica Gleb Wataghin at Unicamp for its hospitality during the final phases of this work. This work was supported in part by the US Department of Energy (DOE) under grant \#DE-SC0010143 and in part by the National Science Foundation under grant No.~PHY-1630782. AdG also acknowledges support from the S\~ao Paulo Research Foundation (FAPESP) through the Visiting Professor Fellowship No.~2026/20892-3. ST was supported by the National Science Foundation (NSF) under Grant Numbers AST-2149425 and AST-2446392. Any opinions, findings, and conclusions or recommendations expressed in this material are those of the author(s) and do not necessarily reflect the views of the NSF.


\bibliographystyle{utphys}
\bibliography{References}

@article{DoubleChooz:2006vya,
    author = "Ardellier, F. and others",
    collaboration = "Double Chooz",
    title = "{Double Chooz: A Search for the neutrino mixing angle theta(13)}",
    eprint = "hep-ex/0606025",
    archivePrefix = "arXiv",
    month = "6",
    year = "2006"
}

@article{Minakata:2026uuj,
    author = "Minakata, Hisakazu",
    title = "{On the effective atmospheric-scale $\Delta m^2$ in neutrino oscillation}",
    eprint = "2611.32481",
    archivePrefix = "arXiv",
    primaryClass = "hep-ph",
    month = "11",
    year = "2026"
}

@article{NOvA:2025tmb,
    author = "Abubakar, S. and others",
    collaboration = "NOvA",
    title = "{Precision Measurement of Neutrino Oscillation Parameters with 10 Years of Data from the NOvA Experiment}",
    eprint = "2509.04361",
    archivePrefix = "arXiv",
    primaryClass = "hep-ex",
    reportNumber = "FERMILAB-PUB-25-0619-PPD",
    doi = "10.1103/x53y-2b86",
    journal = "Phys. Rev. Lett.",
    volume = "136",
    number = "1",
    pages = "011802",
    year = "2026"
}

@article{T2K:2023smv,
    author = "Abe, K. and others",
    collaboration = "T2K",
    title = "{Measurements of neutrino oscillation parameters from the T2K experiment using $3.6\times 10^{21}$ protons on target}",
    eprint = "2303.03222",
    archivePrefix = "arXiv",
    primaryClass = "hep-ex",
    doi = "10.1140/epjc/s10052-023-11819-x",
    journal = "Eur. Phys. J. C",
    volume = "83",
    number = "9",
    pages = "782",
    year = "2023"
}

@article{T2K:2025wet,
    author = "Abubakar, S. and others",
    collaboration = "T2K, NOvA",
    title = "{Joint neutrino oscillation analysis from the T2K and NOvA experiments}",
    eprint = "2510.19888",
    archivePrefix = "arXiv",
    primaryClass = "hep-ex",
    reportNumber = "FERMILAB-PUB-25-0132-PPD",
    doi = "10.1038/s41586-025-09599-3",
    journal = "Nature",
    volume = "646",
    number = "8086",
    pages = "818--824",
    year = "2025"
}

@article{Denton:2024thm,
    author = "Denton, Peter B. and Parke, Stephen J.",
    title = "{Smallness of matter effects in long-baseline muon neutrino disappearance}",
    eprint = "2401.10326",
    archivePrefix = "arXiv",
    primaryClass = "hep-ph",
    reportNumber = "FERMILAB-PUB-24-0013-T",
    doi = "10.1103/PhysRevD.109.053002",
    journal = "Phys. Rev. D",
    volume = "109",
    number = "5",
    pages = "053002",
    year = "2024"
}

@article{Mishra:2023jlq,
    author = "Mishra, Nityasa and Strigari, Louis E.",
    title = "{Solar neutrinos with CE{\ensuremath{\nu}}NS and flavor-dependent radiative corrections}",
    eprint = "2305.17827",
    archivePrefix = "arXiv",
    primaryClass = "hep-ph",
    reportNumber = "MI-HET-812",
    doi = "10.1103/PhysRevD.108.063023",
    journal = "Phys. Rev. D",
    volume = "108",
    number = "6",
    pages = "063023",
    year = "2023"
}

@article{Kelly:2024tvh,
    author = "Kelly, Kevin J. and Mishra, Nityasa and Rai, Mudit and Strigari, Louis E.",
    title = "{muon-neutrino and tau-neutrino elastic scattering in Borexino}",
    eprint = "2407.03174",
    archivePrefix = "arXiv",
    primaryClass = "hep-ph",
    reportNumber = "MI-HET-836",
    doi = "10.1103/PhysRevD.110.113004",
    journal = "Phys. Rev. D",
    volume = "110",
    number = "11",
    pages = "113004",
    year = "2024"
}

@article{Brdar:2023ttb,
    author = "Brdar, Vedran and Xu, Xun-Jie",
    title = "{Beyond tree level with solar neutrinos: Towards measuring the flavor composition and CP violation}",
    eprint = "2306.03160",
    archivePrefix = "arXiv",
    primaryClass = "hep-ph",
    reportNumber = "CERN-TH-2023-097",
    doi = "10.1016/j.physletb.2023.138255",
    journal = "Phys. Lett. B",
    volume = "846",
    pages = "138255",
    year = "2023"
}

@article{Denton:2023qmd,
    author = "Denton, Peter B.",
    title = "{Probing CP Violation with Neutrino Disappearance Alone}",
    eprint = "2309.03262",
    archivePrefix = "arXiv",
    primaryClass = "hep-ph",
    doi = "10.1103/PhysRevLett.133.031801",
    journal = "Phys. Rev. Lett.",
    volume = "133",
    number = "3",
    pages = "031801",
    year = "2024"
}

@article{Denton:2023zwa,
    author = "Denton, Peter B. and Gehrlein, Julia",
    title = "{Solar parameters in long-baseline accelerator neutrino oscillations}",
    eprint = "2302.08513",
    archivePrefix = "arXiv",
    primaryClass = "hep-ph",
    reportNumber = "CERN-TH-2023-015, CERN-TH-2023-015",
    doi = "10.1007/JHEP06(2023)090",
    journal = "JHEP",
    volume = "06",
    pages = "090",
    year = "2023"
}

@article{JUNO:2022mxj,
    author = "Abusleme, Angel and others",
    collaboration = "JUNO",
    title = "{Sub-percent precision measurement of neutrino oscillation parameters with JUNO}",
    eprint = "2204.13249",
    archivePrefix = "arXiv",
    primaryClass = "hep-ex",
    doi = "10.1088/1674-1137/ac8bc9",
    journal = "Chin. Phys. C",
    volume = "46",
    number = "12",
    pages = "123001",
    year = "2022"
}

@article{Machado:2026shm,
    author = "Machado, Pedro A. N. and Pinheiro, Jo{\~a}o Paulo",
    title = "{Where does the neutrino Mass Ordering preference come from?}",
    eprint = "2611.13629",
    archivePrefix = "arXiv",
    primaryClass = "hep-ph",
    month = "11",
    year = "2026"
}

@article{Hyper-Kamiokande:2018ofw,
    author = "Abe, K. and others",
    collaboration = "Hyper-Kamiokande",
    title = "{Hyper-Kamiokande Design Report}",
    eprint = "1805.04163",
    archivePrefix = "arXiv",
    primaryClass = "physics.ins-det",
    month = "5",
    year = "2018"
}

@article{KamLAND:2008dgz,
    author = "Abe, S. and others",
    collaboration = "KamLAND",
    title = "{Precision Measurement of Neutrino Oscillation Parameters with KamLAND}",
    eprint = "0801.4589",
    archivePrefix = "arXiv",
    primaryClass = "hep-ex",
    doi = "10.1103/PhysRevLett.100.221803",
    journal = "Phys. Rev. Lett.",
    volume = "100",
    pages = "221803",
    year = "2008"
}

@article{JUNO:2015zny,
    author = "An, Fengpeng and others",
    collaboration = "JUNO",
    title = "{Neutrino Physics with JUNO}",
    eprint = "1507.05613",
    archivePrefix = "arXiv",
    primaryClass = "physics.ins-det",
    doi = "10.1088/0954-3899/43/3/030401",
    journal = "J. Phys. G",
    volume = "43",
    number = "3",
    pages = "030401",
    year = "2016"
}

@article{RENO:2012mkc,
    author = "Ahn, J. K. and others",
    collaboration = "RENO",
    title = "{Observation of Reactor Electron Antineutrino Disappearance in the RENO Experiment}",
    eprint = "1204.0626",
    archivePrefix = "arXiv",
    primaryClass = "hep-ex",
    doi = "10.1103/PhysRevLett.108.191802",
    journal = "Phys. Rev. Lett.",
    volume = "108",
    pages = "191802",
    year = "2012"
}

@article{DayaBay:2007fgu,
    author = "Guo, Xinheng and others",
    collaboration = "Daya Bay",
    title = "{A Precision measurement of the neutrino mixing angle $\theta_{13}$ using reactor antineutrinos at Daya-Bay}",
    eprint = "hep-ex/0701029",
    archivePrefix = "arXiv",
    reportNumber = "BNL-77369-2006-IR, LBNL-62137, TUHEP-EX-06-003",
    month = "1",
    year = "2007"
}

@article{deGouvea:2005hk,
    author = "de Gouv\^ea, Andre and Jenkins, James and Kayser, Boris",
    title = "{Neutrino Mass Hierarchy, Vacuum Oscillations, and Vanishing $|U_{e3}|$}",
    eprint = "hep-ph/0503079",
    archivePrefix = "arXiv",
    reportNumber = "FERMILAB-PUB-05-029-T, NUHEP-TH-05-03",
    doi = "10.1103/PhysRevD.71.113009",
    journal = "Phys. Rev. D",
    volume = "71",
    pages = "113009",
    year = "2005"
}

@article{Esteban:2024eli,
    author = "Esteban, Ivan and Gonzalez-Garcia, M. C. and Maltoni, Michele and Martinez-Soler, Ivan and Pinheiro, Jo\~ao Paulo and Schwetz, Thomas",
    title = "{NuFit-6.0: Updated global analysis of three-flavor neutrino oscillations}",
    eprint = "2410.05380",
    archivePrefix = "arXiv",
    primaryClass = "hep-ph",
    reportNumber = "IPPP/24/64, IFT-UAM/CSIC-24-140, YITP-SB-2024-24",
    month = "10",
    year = "2024"
}

@article{ParticleDataGroup:2026mpi,
    author = "Takahashi, F. and others",
    collaboration = "Particle Data Group",
    title = "{Review of Particle Physics}",
    doi = "10.1142/s0217751x26300115",
    journal = "Int. J. Mod. Phys. A",
    volume = "41",
    number = "22",
    pages = "2630011",
    year = "2026"
}

@article{Huber:2007em,
    author = {Huber, Patrick and Kopp, Joachim and Lindner, Manfred and Rolinec, Mark and Winter, Walter},
    title = {New features in the simulation of neutrino oscillation experiments with GLoBES 3.0},
    eprint = {hep-ph/0701187},
    archivePrefix = {arXiv},
    doi = {10.1016/j.cpc.2007.05.004},
    journal = {Comput. Phys. Commun.},
    volume = {177},
    pages = {432--438},
    year = {2007}
}

@article{DUNE:2020lwj,
    author = "Abi, Babak and others",
    collaboration = "DUNE",
    title = "{Deep Underground Neutrino Experiment (DUNE), Far Detector Technical Design Report, Volume I Introduction to DUNE}",
    eprint = "2002.02967",
    archivePrefix = "arXiv",
    primaryClass = "physics.ins-det",
    reportNumber = "FERMILAB-PUB-20-024-ND, FERMILAB-DESIGN-2020-01",
    doi = "10.1088/1748-0221/15/08/T08008",
    journal = "JINST",
    volume = "15",
    number = "08",
    pages = "T08008",
    year = "2020"
}

@article{DUNE:2020ypp,
    author = "Abi, Babak and others",
    collaboration = "DUNE",
    title = "{Deep Underground Neutrino Experiment (DUNE), Far Detector Technical Design Report, Volume II: DUNE Physics}",
    eprint = "2002.03005",
    archivePrefix = "arXiv",
    primaryClass = "hep-ex",
    reportNumber = "FERMILAB-PUB-20-025-ND, FERMILAB-DESIGN-2020-02",
    doi = "10.2172/1599307",
    month = "2",
    year = "2020"
}

@article{Kopp:2024lch,
    author = "Kopp, Joachim and Machado, Pedro and MacMahon, Margot and Martinez-Soler, Ivan",
    title = "{Improving Neutrino Energy Reconstruction with Machine Learning}",
    eprint = "2405.15867",
    archivePrefix = "arXiv",
    primaryClass = "hep-ph",
    reportNumber = "CERN-TH-2024-066, MITP-24-052, FERMILAB-PUB-24-0276-T, IPPP/24/26",
    month = "5",
    year = "2024"
}

@article{dunec,
      author = "A. Abed Abud and others",	
      title="{DUNE Phase II: Scientific Opportunities, Detector Concepts, Technological Solutions}", 
      collaboration="DUNE",
      year="2024",
      eprint="2408.12725",
      archivePrefix="arXiv",
      primaryClass="physics.ins-det",
      url="https://arxiv.org/abs/2408.12725" 
}

@article{Nunokawa:2005nx,
    author = "Nunokawa, Hiroshi and Parke, Stephen J. and Zukanovich Funchal, Renata",
    title = "{Another possible way to determine the neutrino mass hierarchy}",
    eprint = "hep-ph/0503283",
    archivePrefix = "arXiv",
    reportNumber = "FERMILAB-PUB-05-041-T",
    doi = "10.1103/PhysRevD.72.013009",
    journal = "Phys. Rev. D",
    volume = "72",
    pages = "013009",
    year = "2005"
}

@article{Minakata:2006gq,
    author = "Minakata, H. and Nunokawa, H. and Parke, Stephen J. and Zukanovich Funchal, R.",
    title = "{Determining neutrino mass hierarchy by precision measurements in electron and muon neutrino disappearance experiments}",
    eprint = "hep-ph/0607284",
    archivePrefix = "arXiv",
    reportNumber = "FERMILAB-PUB-06-231-T",
    doi = "10.1103/PhysRevD.74.053008",
    journal = "Phys. Rev. D",
    volume = "74",
    pages = "053008",
    year = "2006"
}

@article{Parke:2016joa,
    author = "Parke, Stephen",
    title = "{What is $\Delta m^2_{ee}$ ?}",
    eprint = "1601.07464",
    archivePrefix = "arXiv",
    primaryClass = "hep-ph",
    reportNumber = "FERMILAB-PUB-16-020-T",
    doi = "10.1103/PhysRevD.93.053008",
    journal = "Phys. Rev. D",
    volume = "93",
    number = "5",
    pages = "053008",
    year = "2016"
}

@article{dayabayc,
      collaboration="Daya Bay",
      title="{Precision measurement of reactor antineutrino oscillation at kilometer-scale baselines by Daya Bay}", 
      author="F. P. An and others",
      year="2022",
      eprint="2211.14988",
      archivePrefix="arXiv",
      primaryClass="hep-ex",
      url="https://arxiv.org/abs/2211.14988" 
}

@article{Buchner2014,
  author        = {Buchner, J. and Georgakakis, A. and Nandra, K. and Hsu, L.-Y. and Rangel, C. and Brightman, M. and Merloni, A. and Salvato, M. and Donley, J. L. and Koekemoer, A. M.},
  title         = {{X-ray spectral modelling of the AGN population in the COSMOS field in the presence of absorptive obscuration}},
  journal       = {Astronomy \& Astrophysics},
  archiveprefix = {arXiv},
  eprint        = {1402.0004},
  primaryclass  = {astro-ph.HE},
  year          = {2014},
  volume        = {564},
  pages         = {A125},
  doi           = {10.1051/0004-6361/201322971},
  url="https://johannesbuchner.github.io/PyMultiNest/"
}

@article{Marshall:2019vdy,
    author = "Marshall, Chris M. and McFarland, Kevin S. and Wilkinson, Callum",
    title = "{Neutrino-electron elastic scattering for flux determination at the DUNE oscillation experiment}",
    eprint = "1910.10996",
    archivePrefix = "arXiv",
    primaryClass = "hep-ex",
    doi = "10.1103/PhysRevD.101.032002",
    journal = "Phys. Rev. D",
    volume = "101",
    number = "3",
    pages = "032002",
    year = "2020"
}

@misc{FieldsDUNEFluxes,
  author       = {Fields, Laura},
  title        = {{DUNE} Fluxes},
  howpublished = {\url{https://sites.nd.edu/laura-fields/dune-fluxes/}}
}

@article{Minakata:2017ahk,
    author = "Minakata, Hisakazu",
    title = "{An Effective Two-Flavor Approximation for Neutrino Survival Probabilities in Matter}",
    eprint = "1702.03332",
    archivePrefix = "arXiv",
    primaryClass = "hep-ph",
    reportNumber = "YACHAY-PUB-17-02-PN",
    doi = "10.1007/JHEP05(2017)043",
    journal = "JHEP",
    volume = "05",
    pages = "043",
    year = "2017"
}

@article{Parke:2024xre,
    author = "Parke, Stephen J. and Zukanovich-Funchal, Renata",
    title = "{Mass ordering sum rule for the neutrino disappearance channels in T2K, NOvA, and JUNO}",
    eprint = "2404.08733",
    archivePrefix = "arXiv",
    primaryClass = "hep-ph",
    reportNumber = "FERMILAB-PUB-24-0117-T",
    doi = "10.1103/PhysRevD.111.013008",
    journal = "Phys. Rev. D",
    volume = "111",
    number = "1",
    pages = "013008",
    year = "2025"
}

\end{document}